\documentclass[aps,prl,twocolumn,10pt]{revtex4-2}
\usepackage[utf8]{inputenc}
\usepackage{amsmath,amssymb}
\usepackage{hyperref}
\usepackage{mathrsfs}
\usepackage{xcolor}
\hypersetup{colorlinks=true,linkcolor=blue,citecolor=blue,urlcolor=blue,
 pdftitle={Exact Sum Rules on the Coulomb Branch of N=4 Super Yang--Mills},
 pdfauthor={Bruno Fernandes, Vasco Goncalves, Shota Komatsu}}

\begin{document}

\title{Exact Sum Rules on the Coulomb Branch of \texorpdfstring{$\mathcal N=4$}{N=4} Super Yang--Mills}
\author{Bruno Fernandes$^{a}$, Vasco Gon\c{c}alves$^{a}$, Shota Komatsu$^{b}$}
\affiliation{$^{a}$\,Centro de F\'isica do Porto, Departamento de F\'isica e Astronomia,\\
Faculdade de Ci\^encias da Universidade do Porto,\\
Rua do Campo Alegre 687, 4169-007 Porto, Portugal}
\affiliation{$^{b}$\,Abdus Salam Centre for Theoretical Physics, Imperial College London, SW7 2AZ London, United Kingdom}

\begin{abstract}
We present exact expressions for integrated two-point functions on the Coulomb branch of $\mathcal{N}=4$ supersymmetric Yang-Mills theory at finite coupling. Translated to the Källén–Lehmann representation, our results give nonperturbative sum rules for the spectral density. The derivation relies on the relation between large-charge observables and Coulomb branch physics: we compute the integrated two-point functions by taking a careful limit of the integrated four-point functions of two light and two heavy half-BPS operators, known exactly from supersymmetric localization. We analyze in detail the case of SU(2) gauge group as well as the large-$N$ limit, and verify agreement with direct perturbative calculations at weak coupling. The results provide a rare example of an exact, nonperturbative probe of massive gauge dynamics at finite coupling.
\end{abstract}
\maketitle

\section{Introduction}
\vspace{-10pt}
Correlation functions in massive interacting quantum field theories (QFT) encode a wealth of dynamical information. At short distances, two-point functions of local operators probe the operator product expansion (OPE) near the ultraviolet fixed point, while at large distances they probe the spectrum of particles in the asymptotic states. By relating these two, one can constrain infrared physics from ultraviolet data, as exemplified by the Shifman–Vainshtein–Zakharov (SVZ) sum rules \cite{Shifman:1978bx,Shifman:1978by} in quantum chromodynamics, which express hadronic observables in terms of perturbatively calculable Wilson coefficients and nonperturbative vacuum condensates. The flip side of this rich physics is that computing such correlators at finite coupling is extremely challenging: the SVZ sum rules require independent nonperturbative input in the form of vacuum condensates, which are difficult to compute analytically.

In this Letter, we derive exact sum rules in arguably the simplest massive interacting gauge theory in four dimensions: $\mathcal{N}=4$ supersymmetric Yang–Mills theory (SYM) on the Coulomb branch. Combining supersymmetric localization \cite{Binder:2019jwn,Dorigoni:2021bvj,Dorigoni:2021guq} with the large-charge expansion \cite{Hellerman:2015nra,Hellerman:2017sur,Hellerman:2018xpi,Bourget:2018obm,Ivanovskiy:2024vel}, we compute integrated two-point functions as exact functions of the coupling constant. Through the K\"all\'en--Lehmann representation, these results become sum rules for the spectral density.  Unlike the SVZ sum rules, whose nonperturbative side requires vacuum condensates as independent input, here the right-hand side is known exactly, providing a direct constraint on the massive dynamics at finite coupling.

\vspace{-10pt}
\section{Setup and Results}
\label{sec:setup}
The {\it Coulomb branch} of $\mathcal N=4$ SYM is defined by giving constant diagonal VEVs 
$
\Phi^I_0 = \textrm{diag}(v_1^I,\dots,v_N^I)
$
to the six adjoint scalar fields $\Phi^{I}$. These VEVs do not change the vacuum energy, but generate masses to the fields in off-diagonal components $(i,j)$ whenever $v_i^I\neq v_j^I$. We focus on the case where all the VEVs are aligned ($v_j^{I}\propto v^{I}$) and the vacuum preserves the $SO(5)$ subgroup of the $SO(6)$ R-symmetry.

We study two-point functions of protected \textbf{20}' operators in these vacua:
\begin{equation}
    O_2(x,Y) \propto \textrm{tr}\left[(Y\cdot \Phi)^2\right], \quad Y^2=0\,.
\end{equation}
The proportionality constant is chosen so that their two-point function is unit-normalized in the conformal theory,
\begin{equation}
    \langle O_2(x_1,Y_1)O_2(x_2,Y_2)\rangle = \frac{(Y_1\cdot Y_2)^2}{x_{12}^4}.
\end{equation}
The breaking of R-symmetry allows for three tensor structures on the Coulomb branch \cite{Ivanovskiy:2024vel},
\begin{equation}
\label{2 point R-symmetry decomposition}
\begin{aligned}
    &\langle O_2(x_1,Y_1)O_2(x_2,Y_2)\rangle_{\Phi_0}  = v^4 (Y_1\cdot Y_2)^2 f \\
    &\!\!\!+v^2(Y_1\cdot v)(Y_2\cdot v)(Y_1\cdot Y_2)\tilde{f}_1+(Y_1\cdot v)^2(Y_2\cdot v)^2 \tilde{f}_{2}\,,
    \end{aligned}
\end{equation}
where $v=\sqrt{v\cdot v}$, and $f$ and $\tilde{f}$ are functions of the dimensionless distance $u=v|x_{12}|$. The functions $\tilde{f}_{1},\tilde{f}_2$ are protected and correspond to the dilaton exchange and the disconnected term, respectively \cite{Ivanovskiy:2024vel,Caetano:2023zwe}. The coupling dependence is entirely in $f(u)$.

The main result of this Letter is an exact expression for the
integral of $f$,
\begin{align}
\label{eq:main result introduction}
\mathcal{I}=\int_0^{\infty} du \, u^3 [f(u)-f^{(0)}(u)]\,,
\end{align}
where $f^{(0)}$ is the tree-level contribution given in \eqref{eq:ftree}. The K\"all\'en--Lehmann representation $f(u)=\int_0^\infty d\mu^2\,\rho(\mu^2)\frac{\mu K_1(\mu u)}{4\pi^2u}$ converts this into exact sum rules for the spectral density $\rho(\mu^2)$,
\begin{align}
\label{eq:sumrulegeneral}
\int_0^{\infty} d\mu^2 \, \frac{\rho(\mu^2)-\rho^{(0)}(\mu^2)}{2\pi^2\mu^2}=\mathcal{I}\,,
\end{align}
where $\rho^{(0)}$ is the tree-level contribution \eqref{eq:rho0}. Note that since the dilaton exchange $\tilde{f}_1$ only gives $\propto \delta (\mu^2)$ while $\tilde{f}_2$ does not contain a connected part, we can replace $\rho (\mu^2)$ with $\rho(\mu^2)=\frac{\rho_{\rm total}(\mu^2)}{v^4 (Y_1\cdot Y_2)^2}\,,$ where $\rho_{\rm total}$ is the spectral density of the full two-point function \eqref{2 point R-symmetry decomposition}. Our argument works in general (under a certain assumption that will be specified later), but below we focus on the two simple yet physically important cases and present exact expressions of $\mathcal{I}$.
\subsection{Planar limit} 
 First, we consider the planar limit of the $U(N)$ gauge theory, where $N\to\infty$ with the 't Hooft coupling $\lambda = g_{\rm YM}^2 N$ fixed. We choose the VEV to be
\begin{equation}
    \Phi^I_0=\textrm{diag}(v^I,0,\dots,0)\,,
\end{equation}
which breaks $U(N)$ to $U(1)\times U(N-1)$. This setup is holographically dual to a single probe D3-brane in AdS at a fixed radial position \cite{Ivanovskiy:2024vel,Alday:2025pmg,Coronado:2025xwk}.

The result for the integrated two-point function reads
\begin{align}\label{eq:planar-exact}
N\mathcal I_{\rm planar}
=\frac{1}{2}\int_0^\infty
\frac{t\,dt}{\sinh^2\frac{t}{2}}
\left[
1-\frac{J_0(2gt)J_1(2gt)}{gt}
\right]\,,
\end{align}
where $g=\sqrt{\lambda}/(4\pi)$ and $J_n$ is the Bessel function.
At weak coupling, this function has the series expansion
\begin{equation}\label{eq:I planar perturbative introduction}
\begin{aligned}
N \mathcal{I}_{\rm planar}
 =2\sum_{\ell=1}^\infty
(-1)^{\ell+1}\zeta_{2\ell+1}\binom{2\ell+1}{\ell}^{\!2}
 g^{2\ell}\,,
\end{aligned}
\end{equation}
with $\zeta_n=\zeta(n)$ being the zeta function. The series converges for $|g|<1/4$. At strong coupling, it gives
\begin{align}
\begin{aligned}
N\mathcal I_{\rm planar}\sim&
2\log g+2\gamma_E+2+\frac{1}{24g^2}\\
&-4\sum_{n=0}^{\infty}
\frac{(n+1)
\left(\frac{1}{2}\right)_n^2
\left(\frac{3}{2}\right)_n}{n!}
\frac{\zeta_{2n+3}}{(4\pi g)^{2n+3}}
.
\end{aligned}
\end{align}
\subsection{SU(2)}
Second, we consider the theory with SU(2) gauge group, with the VEV 
\begin{align}
\Phi_0^I=\textrm{diag}(v^I,-v^I)/2\,,
\end{align}
breaking SU(2) to U(1). The integrated two-point function admits the following exact expression,
\begin{align}
  \label{eq:SU2-exact}
  \mathcal{I}_{\rm SU(2)} = \mathcal I_1(\mu_{1,0})
+\sum_{\substack{q\geq1,\ p\in\mathbb Z\\
\gcd(p,q)=1}}
\mathcal I_2(\mu_{p,q}),
\end{align}
where $\mu_{p,q}$ is proportional to the BPS particle mass with charge $(p,q)$
\begin{align}
\label{eq:mu and tau definition}
\mu_{p,q}^2
=\frac{|p+q\tau|^2}{4\pi\tau_2}\,,\qquad \tau=\frac{\theta}{2\pi}+\frac{4\pi i}{g_{\rm YM}^2},
\end{align}
with $(1,0)$ being the W-boson,
and $\mathcal{I}_{1,2}$ read
\begin{align}
\begin{aligned}
\mathcal I_1(x)
&=\frac{2}{3}\int_0^\infty
\frac{dt}{e^t-1}
\left[1-k(x^2t^2)\right],\\
\mathcal I_2(x)
&=-\frac{1}{3}\int_0^\infty\frac{dt}{t}
\left[
t\coth\frac{t}{2}-2-\frac{t^2}{6}
\right]k(x^2t^2)\,,
\end{aligned}
\end{align}
with
$
k(x)=e^{-x}\left(1-9x+8x^2-\frac{4}{3}x^3\right)$.

At weak coupling, it admits the trans-series expansion,
\begin{align}
\mathcal I_{\rm SU(2)}
\sim \frac{1}{3}
\sum_{k=0}^{\infty}
e^{-\frac{8\pi^2 k}{g_{\rm YM}^2}}
\cos(k\theta)
\sum_{\ell=\delta_{k,0}}^{\infty}
c_{k,\ell}
\left(\frac{g_{\rm YM}^2}{16\pi^2}\right)^\ell,
\end{align}
with
\begin{equation}
\begin{aligned}
&c_{k,\ell}
=\frac{2(-1)^\ell(2\ell+1)!}{\ell!}
 \\
& \sum_{\substack{m\geq 1,\ n\geq 0\\ mn=k}}
\frac{1}{(m+n)^{2\ell+1}}
\left[
1-2(\ell+1)\frac{(m-n)^2}{(m+n)^2}
\right].
\end{aligned}
\end{equation}
The first few orders in the expansion read
\begin{equation}\label{eq:SU2weak}
\begin{aligned}
 \mathcal{I}_{\mathrm{SU}(2)}
 &=\frac{3\zeta_3g_{\rm YM}^2}{4\pi^2}
   \!-\!\frac{25\zeta_5g_{\rm YM}^4}{32\pi^4}
   \!+\!\frac{245\zeta_7g_{\rm YM}^6}{256\pi^6}\!+\!\cdots.
\end{aligned}
\end{equation}
\subsection{Tree-level contributions}
The tree-level contributions in Eqs. \eqref{eq:main result introduction} and \eqref{eq:sumrulegeneral} can be found simply by performing the tree-level Wick contraction on the Coulomb branch, and are given by
\begin{align}\label{eq:ftree}
\begin{aligned}
f_{\rm planar}^{(0)}(u)
 &=\frac{2}{Nu^4}\left[(uK_1(u))^2+\frac{N-2}{2}\right],\\
 f_{\rm SU(2)}^{(0)}(u)
 &=\frac{2}{3u^4}\left[(uK_1(u))^2+\frac{1}{2}\right],
\end{aligned}
\end{align}
and
\begin{equation}\label{eq:rho0}
\begin{aligned}
 \rho_{\rm planar}^{(0)}(\mu^2)&= \frac{\pi^2}{N}
\left[
2\sqrt{1-\frac{4}{\mu^2}}\,
\Theta(\mu^2-4)+N-2
\right],\\
 \rho_{\mathrm{SU}(2)}^{(0)}(\mu^2)&=\frac{2\pi^2}{3}\left[\sqrt{1-\frac4{\mu^2}}\,\Theta(\mu^2-4)+\frac{1}{2}\right].
\end{aligned}
\end{equation}

\section{Derivation}

\subsection{Coulomb branch from large-charge limit}
Our derivation  relies on two
key ingredients. The first is the
connection between the large-charge sector and the Coulomb branch
discussed in~\cite{Ivanovskiy:2024vel,Caetano:2023zwe}. Concretely, we use the symmetric Schur operator with charge $J$
\begin{align}
S_J(x,Y)=\oint_{0} \frac{dt}{2\pi i\,t^{J+1}}
\frac{1}{\det[1-t (Y\cdot \Phi)]}\,,
\end{align}
as the large charge operator. In the planar limit, this choice is crucial for realizing the symmetry breaking $U(N)\to U(1)\times U(N-1)$ \cite{Ivanovskiy:2024vel} while, in SU(2), it is  simply proportional to ${\rm tr}[(Y\cdot \Phi)^2]^{J/2}$, with $J$ even. We then consider the ratio of correlation functions,
\begin{equation}\label{eq:G definition}
 \!\!\!G_J=
 \frac{\langle S_J(x_1,Y_1)O_2(x_2,Y_2)
O_2(x_3,Y_3)S_J(x_4,Y_4)\rangle}
 {\langle S_J(x_1,Y_1)S_J(x_4,Y_4)\rangle}.
\end{equation}
in a special kinematics  $Y_4=\overline{Y}_1$ and
\begin{align}\label{eq:kinematics}
 x_1=-x_4=R\vec{n}\,,\qquad x_2=-x_3=\vec{x}/2\,
\end{align}
with $n^2=1$. The conjectures in \cite{Caetano:2023zwe, Ivanovskiy:2024vel} relate the large-charge limit of $G_J$ to the two-point function on the Coulomb branch,
\begin{align}\label{eq:4ptToCB}
\begin{split}
 \int \frac{d^3 n}{2\pi^2}\, \lim_{\rm CB} G_J=\int_{0}^{2\pi}\!\!\!\frac{d\alpha}{2\pi}\,\langle O_2(x_2)O_2(x_3)  \rangle_{\Phi_0 (\alpha)}\,,
\end{split}
\end{align}
where the limit on the left hand side is defined by
\begin{align}\label{eq:CBlimit}
{\rm CB:}\,\,R,J\to \infty\,, \quad \frac{g_{\rm YM}\sqrt{J}}{R}\left(=\frac{\sqrt{\lambda \frac{J}{N}}}{R}\right)\text{ : fixed} 
\end{align}
while the VEV $\Phi_0(\alpha)$ and its magnitude $v$ are given by
\begin{equation}
\Phi_0^I(\alpha)=v\,
 \frac{e^{i\alpha}Y_1^I+e^{-i\alpha}Y_4^I}
 {\sqrt{2Y_1\cdot Y_4}}H\,,
\end{equation}
with
\begin{align}\label{eq:vJRmap}
\begin{aligned}
\text{Planar: }&H={\rm diag}(1,0,\ldots,0)\,, &v=\frac{g_{\rm YM}\sqrt J}{\pi R}\,,\\
\text{SU(2): }&H={\rm diag}(1,-1)/2 \,,&v=\frac{g_{\rm YM}\sqrt{2J}}{\pi R}\,.
\end{aligned}
\end{align}
For later purposes, it is convenient to rewrite the left hand side of \eqref{eq:4ptToCB} using the rotational invariance of $G_J$:
\begin{align}
\frac{2}{\pi}\int_0^{\pi}d\varphi\sin^2\varphi \,\lim_{\rm CB}G_J\qquad (\cos\varphi:=\vec{x}\cdot \vec{n}/x ),
\end{align}
where $x=|\vec{x}|$. Next we use this map to rewrite the large-charge limit of the integrated four-point functions into integrated two-point functions on the Coulomb branch. To define the integrated four-point function, we isolate the interacting part $H_J$ of $G_J$ \eqref{eq:G definition},
\begin{equation}
 G_J=G_{J,\rm free}+\frac{\mathcal{R}}{d_{14}^2} H_J(z,\bar z),
 \qquad d_{ij}=\frac{Y_i\cdot Y_j}{x_{ij}^2},
\end{equation}
where~\cite{Nirschl:2004pa,Dolan:2004iy,Paul:2022piq}
\begin{equation}\label{eq:R factor definition}
 \mathcal{R}=d_{13}^2d_{24}^2
 \frac{(z-\alpha)(z-\bar\alpha)(\bar z-\alpha)(\bar z-\bar\alpha)}
 {(1-z)^2(1-\bar z)^2}\,,
\end{equation}
and the cross ratios are given by
\begin{align}\label{eq:cr definition}
\begin{aligned}
 &z\bar z=\frac{x_{12}^2x_{34}^2}{x_{13}^2x_{24}^2},\qquad
 &(1-z)(1-\bar z)=\frac{x_{23}^2x_{14}^2}{x_{13}^2x_{24}^2},\\
&\alpha\bar\alpha=\frac{Y_{12}Y_{34}}{Y_{13}Y_{24}},\qquad
 &(1-\alpha)(1-\bar\alpha)=\frac{Y_{23}Y_{14}}{Y_{13}Y_{24}},
 \end{aligned}
\end{align}
with $Y_{ij}=Y_i\cdot Y_j$. Then, the integrated four-point function $I_J$ is given by~\cite{Paul:2022piq,Brown:2024tru}
\begin{equation}\label{eq:I coulomb}
I_J=\frac1{4\pi}\int_{\mathbb C}d^2z\,
 \frac{(z-\bar z)^2}{(1-z)^2(1-\bar z)^2}H_J(z,\bar z).
\end{equation}
To take the Coulomb-branch limit, we first express \eqref{eq:I coulomb} in terms of $z=1-\rho e^{i\phi}$:
\begin{equation}\label{eq:I coulomb angular}
 I_J=-\frac2\pi\int_0^\infty\frac{d\rho}{\rho}
 \int_0^\pi d\phi\,\sin^2\phi\,H_J(z,\bar z).
\end{equation}
This integral extends over the entire complex
plane, well beyond the Coulomb-branch kinematic regime
of~\eqref{eq:kinematics} and~\eqref{eq:CBlimit}. 
It is thus unclear \emph{a priori} whether the limit
$J\to\infty$  gives the integrated two-point function on the
Coulomb branch.
Assuming for now that this regime indeed dominates at large $J$, we evaluate
$\rho$ and $\phi$ in~\eqref{eq:I coulomb angular} for the kinematics
of~\eqref{eq:kinematics} and \eqref{eq:CBlimit}. Using~\eqref{eq:R factor definition} and~\eqref{eq:cr definition},
we find \footnote{The map for $\rho$ and $\phi$ follows from
\begin{equation}
 z=\left(\frac{2R-xe^{i\varphi}}{2R+xe^{i\varphi}}\right)^2
  =1-\frac{2x}{R}e^{i\varphi}+O\!\left(\frac{x^2}{R^2}\right).
\end{equation}} in the $R\to \infty$ limit,
\begin{align}
\rho \to \frac{2x}{R}, \qquad \phi \to \varphi, \qquad \frac{\mathcal{R}}{d_{14}^2}\to \frac{(Y_{23})^2}{x^4}\,.
\end{align}
We can thus rewrite the right hand side of \eqref{eq:I coulomb angular} as
\begin{align}\label{eq:intermediate}
\lim_{J\to \infty}I_J\overset{?}{=}&-\frac{2}{\pi}\int_0^{\infty}\frac{dx}{x}  \int_0^{\pi} d\varphi \sin^2\varphi \, \,\\
&
 \times x^4\lim_{\rm CB}\left.\left(G_J-G_{J,{\rm free}}\right)\right|_{(Y_{23})^2}\,,\nonumber
\end{align}
where $|_{(Y_{23})^2}$ denotes the term proportional to $(Y_{23})^2$.

Finally, we  apply the map \eqref{eq:4ptToCB} to $G_J$ to rewrite \eqref{eq:intermediate} in terms of the Coulomb-branch two-point function. As a result, we get a candidate relation
\begin{align}
\label{eq:divergent map}
\lim_{J \to \infty}I_J\overset{?}{=}-\int_0^{\infty} du \,u^3 \bar{f}(u)\,.
\end{align}
Here $\bar{f}(u)$ is given by
\begin{align}
\bar{f}(u)=f(u)-\frac{1}{u^4}\,,
\end{align}
where $-1/u^4$ comes from the subtraction of $\left.G_{J,{\rm free}}\right|_{(Y_{23})^2}$.

\subsection{Infrared divergence and its resolution}
Unfortunately, the conjectured relation \eqref{eq:divergent map} does not work as it stands since both sides contain logarithmic infrared (IR) divergences. On the left hand side,  $I_J$ is known to behave at large $J$ as 
\begin{equation}
    I_J = c_0\log J + c_1 + O(1/J)\,,
\end{equation}
 where $c_{0}$ does not depend on the coupling constant while $c_1$ does  \cite{Brown:2025huy,Paul:2023rka}. Under the map \eqref{eq:vJRmap}, this translates to a logarithmic IR divergence,
\begin{align}\label{eq:IRdivergenceofIJ}
\lim_{\rm CB} I_J \sim 2c_0\log R +\tilde{c}_1 +O(1/R)\,\overset{R\to \infty}{\to} \infty,
\end{align}
where $\tilde{c}_1$ depends both on $v$ and the coupling constant.
The same divergence arises on the right hand side, where the
$1/u^4$ tail of $\bar{f}(u)$ at large $u$ gives rise to a
logarithmically divergent integral, $\int^\infty du/u$.

How can we remedy this? The key to resolving this problem lies in two observations.  First, the coefficient $c_0$ of the logarithmic divergence on the left hand side is coupling-independent. Second, the $1/u^4$ term responsible for the IR divergence on the
right hand side arises only at tree level. These observations suggest that one can remove the divergence and write a finite relation simply by removing the coupling-independent term from both sides. On the right hand side, this can be achieved simply by removing the tree-level piece $\bar{f}^{(0)}(u)=f^{(0)}(u)-1/u^4$. On the left hand side, we first perform the large $J$ expansion to isolate the $\log J$ term. For the planar limit, this gives \cite{Brown:2025huy} 
\begin{align}
NI_J=&2 + 2\gamma_E + \log\left(\frac{\lambda J/N}{16\pi^2}\right)\\
&+ 2\sum_{\ell=1}^\infty\zeta_{2\ell+1}\Big(\frac{-\lambda}{16\pi^2}\Big)^\ell\binom{2\ell+1}{\ell}^2 +O(J^{-1})\,,\nonumber
\end{align}
while, for SU(2), we get \cite{Paul:2023rka}
\begin{align}
I_J=\frac{\log(2J) + \gamma_E - 2}{3} + H^{(2)}(\tau) +O(J^{-1})\,,
\end{align}
where $H^{(2)}$ is a function defined in \cite{Paul:2023rka}.
We then translate these into the large $R$ expansions using the map \eqref{eq:vJRmap}, remove the coupling-independent part $I^{(0)}_J$ and take the large $R$ limit. This leads to
\begin{align}\label{eq:correctedmap}
\mathcal{I}\equiv -\lim_{\rm CB} (I_J-I_J^{(0)})=\int du \,u^3 \left(\bar{f}(u)-\bar{f}^{(0)}(u)\right)\,.
\end{align}
$\bar{f}-\bar{f}^{(0)}$ can be further replaced with $f-f^{(0)}$ since the subtraction $-1/u^4$ cancels.
Evaluating $-\displaystyle{\lim_{\rm CB}} (I_J-I_J^{(0)})$ explicitly, we get our main results \eqref{eq:planar-exact} and \eqref{eq:SU2-exact}.

Let us make two further comments. First, the argument above is
admittedly somewhat heuristic, as we have simply identified the
logarithmic divergences and subtracted them by hand. Justifying this
procedure boils down to showing that the large-charge limit commutes
with integration after the subtraction. We leave this for future work.
Second, while we simply subtracted the logarithmic IR divergences on both
sides, a more careful analysis allows us to match
their coefficients as well. See the Supplemental Material for details.

\section{Perturbative checks}
The one-loop Coulomb branch correlator can be computed explicitly in terms of massive Feynman diagrams. We use the shorthand
\begin{equation}
    \int_p\equiv\int\frac{d^4p}{(2\pi)^4}
\end{equation}
and define the dimensionless kite integral
\begin{equation}
 D_{\boldsymbol\nu}(u)=
 \int_{p,q_1,q_2}e^{ip\cdot\boldsymbol u}
 \prod_{i=1}^{5}\frac1{k_i^2+\nu_i^2}
\end{equation}
where $\boldsymbol k=(q_1,q_2,p-q_1,p-q_2,q_1-q_2)$ and $u=|\boldsymbol u|$. We additionally define the integral $D'_{\boldsymbol{\nu}}$ with a $p^2$ numerator insertion
\begin{equation}
    D'_{\boldsymbol\nu}(u)=\int_{p,q_1,q_2}e^{ip\cdot\boldsymbol u}\,p^2\prod_{i=1}^5\frac{1}{k_i^2+\nu_i^2},
\end{equation}
which is related to $D_{\boldsymbol{\nu}}$ by \footnote{Eq.~\eqref{eq:D prime identity} holds for $u>0$. Integrating over all space sets $p=0$, so $\int d^4u\,D'_{\boldsymbol\nu}=0$. This does not contradict Eq.~\eqref{eq:G definition1}. Since $D_{\boldsymbol\nu}\simeq C/u^2$ at short distances, with $C=3\zeta_3/(512\pi^6)$, $D'_{\boldsymbol\nu}$ contains, as a distribution, a contact term $4\pi^2C\,\delta^{(4)}(\boldsymbol u)$ in addition to the right-hand side of Eq.~\eqref{eq:D prime identity}. The moments below, like Eqs.~\eqref{eq:I coulomb} and \eqref{eq:correctedmap}, involve only separated points and do not receive corrections from this term.}
\begin{equation}\label{eq:D prime identity}
 D'_{\boldsymbol\nu}(u)=
 -\frac1{u^3}\frac{d}{du}\left(u^3\frac{dD_{\boldsymbol\nu}}{du}\right).
\end{equation}
\subsection{Planar limit}

The function $f_{\rm planar}(u)$ has the perturbative expansion
\begin{equation}
    f_{\rm planar}(u) = f^{(0)}_{\rm planar}(u) + \lambda f^{(1)}_{\rm planar}(u)+O(\lambda^{2}).
\end{equation}
A direct Feynman diagram computation gives the one-loop correction
\begin{equation}
 f_{\rm planar}^{(1)}(u)
 =-\frac{32\pi^4}{N}\left[D'_{11110}(u)+2D'_{01011}(u)\right].
\end{equation}
Using Eq. \eqref{eq:D prime identity}, the integral in $u$ of each $D'$ is simply the integral of a total derivative
\begin{equation}\label{eq:G definition7}
 \int_0^\infty du\,u^3D'_{\boldsymbol\nu}(u)
 =-\left[u^3\frac{dD_{\boldsymbol\nu}}{du}\right]_0^\infty.
\end{equation}
For the two mass configurations used here the term at infinity vanishes, as one can infer from the Mellin representation in the Supplemental Material. The term at zero is insensitive to the mass configuration, and so one finds \cite{Chetyrkin:1980pr}
\begin{equation}\label{eq:G definition1}
 \int_0^\infty du\,u^3D'_{\boldsymbol\nu}(u)
 =-\frac{3\zeta_3}{256\pi^6},
\end{equation}
for any mass configuration in which the term at infinity vanishes. This result can also be obtained using the Mellin representation of the loop integrals, as detailed in the Supplemental Material. The one-loop Coulomb branch integrated correlator is therefore
\begin{equation}\label{eq:G definition8}
 \int_0^\infty du\,u^3f_{\rm planar}^{(1)}(u)
 =\frac{9\zeta_3}{8\pi^2N},
\end{equation}
which matches the one-loop prediction in Eq. \eqref{eq:I planar perturbative introduction}.

\subsection{SU(2)}

The SU(2) function has the perturbative expansion
\begin{equation}
    f_{\rm SU(2)}(u) = f^{(0)}_{\rm SU(2)}(u) + g_{\rm YM}^2 f^{(1)}_{\rm SU(2)}(u)+O(g_{\rm YM}^{4}).
\end{equation}
The direct one-loop computation in this setup gives
\begin{equation}\label{eq:SU2one-loop}
 f_{\mathrm{SU}(2)}^{(1)}(u)
 =-\frac{64\pi^4}{3}
 \left[D'_{11110}(u)+2D'_{01011}(u)\right].
\end{equation}
The one-loop integrated correlator can then be calculated using Eq.~\eqref{eq:G definition1} and equals 
\begin{equation}
    \mathcal{I}_{\rm SU(2)}^{(1)}=\int_0^\infty du\,u^3f_{\rm SU(2)}^{(1)}(u)=\frac{3\zeta_3}{4\pi^2},   
\end{equation}
in agreement with the predicted one-loop coefficient in Eq. \eqref{eq:SU2weak}.

\section{Conclusion}

Exact results for massive interacting gauge theories in four dimensions are rare. In this work we obtained such results for two-point functions on the Coulomb branch of $\mathcal N=4$ SYM. The key observation is that the large-charge limit of integrated four-point functions of two heavy and two light half-BPS operators, known exactly from supersymmetric localization, computes the integrated two-point function of light operators in the vacuum created by the heavy ones. For $SU(2)$ the result is exact in the complexified coupling and includes all instanton sectors, and in the planar limit it is an explicit function of the 't~Hooft coupling. In both cases we verified it at one loop by a direct computation on the Coulomb branch. 

Several directions are worth exploring. The sum rules constrain the spectral density, including possible bound states of W-bosons \cite{Caron-Huot:2014gia,Bruser:2018jnc}, and it would be interesting to combine them with the analytic structure of form factors and the S-matrix, in the spirit of the form-factor bootstrap \cite{Karateev:2019ymz,Correia:2022dyp,Cordova:2023wjp}. In the planar limit at strong coupling, the W-boson bound states become open strings on the probe D3-brane and the sum rules could help determine the analogue of the Veneziano amplitude in AdS \cite{Alday:2025pmg,Belitsky:2026ieq}. It would also be interesting to study the two-point functions on the Coulomb branch through the lens of integrability at finite coupling \cite{Ivanovskiy:2024vel,Coronado:2025xwk,Demjaha:2025axy}. The unintegrated correlator and its Mellin representation will be discussed in Ref.~\cite{longpaper}. The same strategy applies to higher-rank gauge groups  and other patterns of symmetry breaking, and more generally to $\mathcal N=2$ theories, where integrated correlators with large-charge insertions may be obtained from mass deformations \cite{Chester:2022sqb,Fiol:2023cml,Billo:2023kak,Pini:2024uia}. It would also be interesting to understand whether other localizable observables, such as Wilson-'t Hooft loops and surface operators in the presence of large-charge insertions, give access to Coulomb-branch physics in a similar way. More broadly, our results suggest that large charge combined with localization can turn exact data of conformal theories into exact statements about their massive phases.

\section*{Acknowledgements}
We thank Francesco Galvagno, Andrea Cavaglià, Nicolò Primi, Domenico Orlando and Roberto Tateo for helpful discussions. V.G. is supported by Fundação para a Ciência e Tecnologia (FCT) under the grant CEECIND/03356/2022  and by the FCT grants 2024.00230.CERN and 2023.17511.ICDT.  B.F. is supported by FCT under the grant PRT/BD/154692/2022 with DOI https://doi.org/10.54499/PRT/BD/154692/2022. This project has received funding from the European Union’s Horizon Europe research and innovation programme under the Marie Skłodowska-Curie grant agreement No. 101182937 (HeI).

AI tools (ChatGPT 6.3 Astra and Claude) were used to assist with computations based on the authors' own initial calculations and to edit the manuscript. The authors take full responsibility for the manuscript’s content.

\bibliography{MyBib}

\clearpage
\setcounter{equation}{0}
\renewcommand{\theequation}{S\arabic{equation}}
\renewcommand{\theHequation}{S\arabic{equation}}
\begin{center}\textbf{\large Supplemental Material}\end{center}

\subsection*{Mellin representations of the kite integrals}

We define the Mellin amplitude $\mathcal{M}_{\boldsymbol{\nu}}$ of the kite integral $D_{\boldsymbol{\nu}}$ as
\begin{equation}\label{eq:inverse mellin}
 D_{\boldsymbol\nu}(u)=\int_{\omega_0-i\infty}^{\omega_0+i\infty}\frac{d\omega}{2\pi i}u^{-\omega}\mathcal M_{\boldsymbol\nu}(\omega),
\end{equation}
where $2<\omega_0<4$. Using Eq. \eqref{eq:D prime identity} one can relate the Mellin amplitude of $D_{\boldsymbol{\nu}}'$ to that of $D_{\boldsymbol{\nu}}$ as
\begin{equation}\label{eq:Mellin shift relation}
 \mathcal M'_{\boldsymbol\nu}(\omega)=-(\omega-2)(\omega-4)\mathcal M_{\boldsymbol\nu}(\omega-2).
\end{equation}
This amplitude's convergence strip is shifted to $4<\omega_0<6$. The functions $\mathcal{M}_{\boldsymbol{\nu}}$ can be obtained by using the inverse of Eq. \eqref{eq:inverse mellin}: 
\begin{equation}
    \label{eq:mellin transform}
    \mathcal M_{\boldsymbol\nu}(\omega)=\int_0^\infty du\,u^{\omega-1}D_{\boldsymbol\nu}(u),
\end{equation}
and writing each $D_{\boldsymbol{\nu}}$ in the Fourier representation of \cite{Broadhurst:1993mw}. Writing $\eta=\omega/2-1$, the Mellin amplitudes for the two mass configurations appearing at one loop are
\begin{equation}
 \mathcal M_{11110}(\omega)
 =\frac{\Gamma(\eta)^2}{512\pi^6}
 \big[B_\eta(H_{2\eta}-2H_\eta)+S_\eta\big],
\end{equation}
\begin{equation}
\begin{aligned}
 \mathcal M_{01011}(\omega)
 =\frac{\Gamma(\eta)^2B_\eta}{2048\pi^6}\left[3H_\eta-2H_{2\eta}-H_{-\eta}\right].
\end{aligned}
\end{equation}
The functions $B_\eta$ and $H_\eta$ are defined at complex $\eta$ by
\begin{equation}
    B_\eta=B\left(\tfrac12,\eta\right),\qquad
 H_\eta=\psi(\eta+1)+\gamma_E,
\end{equation}
while $S_\eta$ is given by
\begin{equation}\label{eq:G definition0}
\begin{aligned}
 S_\eta&=\frac{\pi^2}{2}
 -2\int_0^1\frac{dt}{t}(1-t^2)^\eta
 \log\frac{1+t}{1-t}
\end{aligned}
\end{equation}
for $\textrm{Re} \,\eta>-1$. These Mellin representations have the same leading pole
\begin{equation}
    \mathcal{M}_{\boldsymbol{\nu}}(\omega) \sim \frac{3\zeta_3}{512\pi^6}\frac{1}{\omega-2}.
\end{equation}
Using the relation \eqref{eq:Mellin shift relation}, we can see that this pole is cancelled by the factor $(\omega-4)$. Thus, $\mathcal{M}_{\boldsymbol{\nu}}'$ is regular at $\omega=4$. Using Eq. \eqref{eq:mellin transform}, one can identify the Coulomb branch integral as
\begin{equation}
 \int_0^\infty du\,u^3D'_{\boldsymbol\nu}(u)
 =\mathcal{M}'(4)=-\frac{3\zeta_3}{256\pi^6},
\end{equation}
thus providing an alternate way to derive Eq. \eqref{eq:G definition1}.

\subsection*{Matching of tree-level logarithm terms}

The Coulomb branch limit requires $x\ll R$. However, the integral in the RHS of \eqref{eq:divergent map} runs over all values of u. One must therefore be careful, as we may be integrating outside the range of validity of the Coulomb branch map. Let us introduce a cutoff $U=2vR$. At tree level in the planar theory, the integral on the RHS of Eq. \eqref{eq:divergent map} yields
\begin{equation}
    -\int_0^{U}du\,u^3 \bar f^{(0)}_{\rm planar}(u) = \frac{1}{N}+\frac{2}{N}\gamma_E+\frac{2}{N}\log \frac{U}{2} + \dots,
\end{equation}
where $\dots$ denotes terms suppressed in $U$. In Ref. \cite{Brown:2025huy}, the HHLL integrated correlator was computed for the planar SU($N$) theory, with $\beta = J/N$ fixed. Although our setup is in the planar U($N$) theory, the result is the same at leading order in the planar limit. Using our normalization for the light operators, their result reads
\begin{equation}
    I_{\rm ref} = \frac{1}{2N}I_{\rm AdS,0}(\lambda)+\frac{1}{2N}I_{\rm AdS,1}(\lambda,\beta) + O(N^{-2}),
\end{equation}
where the explicit perturbative expansions for $I_{{\rm AdS,}i}$ are given in their equations (4.12) and (4.13). In order to match with our setup, we must take the limit $\beta \gg 1$ with $\lambda$ fixed. The only dependence in $\beta$ comes from $I_{\rm AdS,1}$, whose large-$\beta$ limit is given in Eq. (4.38) of Ref. \cite{Brown:2025huy}:
\begin{equation}
    I_{\rm AdS,1} = 2\log \frac{\lambda \beta}{16\pi^2}+4\gamma_E+4+o(1).
\end{equation}
The $\beta$-independent function $I_{\rm AdS,0}$ controls the corrections in $\lambda$. In our notation,
\begin{equation}
    N\mathcal{I}_{\rm planar}=-\frac{1}{2}I_{\rm AdS,0} = \frac{9 \zeta _3}{8 \pi ^2}\lambda-\frac{25 \zeta _5}{32 \pi ^4}\lambda ^2 + O(\lambda^3),
\end{equation}
and thus does not contribute at tree level. Putting everything together and using $\lambda\beta = (\pi v R)^2$, we obtain the tree-level behaviour
\begin{equation}
    I_{\rm planar}^{(0)} = \frac{2}{N}+\frac{2}{N}\gamma_E+\frac{2}{N}\log \frac{U}{8}+\dots .
\end{equation}
The coefficient in front of the logarithm is the same as the prediction from the putative map \eqref{eq:divergent map}. However, there is a finite contribution missing. This comes from the integration region corresponding to $x\gtrsim R$, which cannot be neglected at tree level. The precise numerical value of this extra contribution depends on the chosen cutoff scale. Likewise, for the SU(2) case, integrating up to the cutoff $U$ gives
\begin{equation}
    -\int_0^{U}du\,u^3 \bar f^{(0)}_{\rm SU(2)}(u) = \frac{1}{3}+\frac{2}{3}\gamma_E+\frac{2}{3}\log \frac{U}{2} + \dots,
\end{equation}
while the corresponding integrated correlator was computed in Ref. \cite{Paul:2023rka}. In our normalization and at fixed complexified coupling $\tau$, the large-charge behaviour of their result is
\begin{equation}
    I_{J} = \frac{1}{3}\log (2J)+\frac{1}{3}(\gamma_E-2)+H^{(2)}(\tau)+O(J^{-1}).
\end{equation}
The perturbative expansion of the function $H^{(2)}$ around $g_{\rm YM}=0$ is given in Eq. (C.6) of Ref. \cite{Paul:2023rka}. Using this result, we can write 
\begin{equation}
    I_{\rm SU(2)}^{(0)} = \frac{2}{3}+\frac{2}{3}\gamma_E+\frac{2}{3}\log \frac{U}{8} + \dots,
\end{equation}
and the loop corrections are given by
\begin{equation}
    \mathcal I_{\rm SU(2)} = \frac{4}{3}+\frac{\gamma_E}{3}+\frac{1}{3}\log\frac{g_{\rm YM}^2}{16\pi^2}-H^{(2)}(\tau).
\end{equation}
Once again, we see a finite mismatch at tree level coming from the large-$u$ region. This is a tree-level artifact due to the protected massless tail.
\end{document}